\documentclass[twocolumn,twocolappendix]{aastex701}

\usepackage{amsmath}

\begin{document}

\title{Relativistic mean motion resonance breaking as a source of eccentric mergers near supermassive black holes}

\author[orcid=0009-0009-1028-5381]{Jordan W.N. Moncrieff}
\affiliation{School of Physics, Mathematics and Computing, University of Western Australia, Crawley WA 6009, Australia}
\affiliation{OzGrav: Australian Research Council Centre of Excellence for Gravitational Wave Discovery, Australia}
\email[show]{jordan.moncrieff@research.uwa.edu.au}  

\author[orcid=0000-0001-7113-723X,gname=Bosque, sname='Sur America']{Evgeni Grishin} 
\affiliation{School of Physics and Astronomy, Monash University, Clayton, VIC 3800, Australia}
\affiliation{OzGrav: Australian Research Council Centre of Excellence for Gravitational Wave Discovery, Australia}
\email[]{evgeni.grishin@monash.edu.au}

\author[orcid=0000-0002-2618-5627]{Fiona H. Panther}
\affiliation{School of Physics, Mathematics and Computing, University of Western Australia, Crawley WA 6009, Australia}
\affiliation{OzGrav: Australian Research Council Centre of Excellence for Gravitational Wave Discovery, Australia}
\email[]{fiona.panther@uwa.edu.au}

\author[orcid=0000-0001-5371-3432]{Alessandro A. Trani}
\affiliation{Departamento de Astronom\'ia, Facultad Ciencias F\'isicas y Matem\'aticas, Universidad de Concepci\'on, 4030000, Concepci\'on, Chile}
\affiliation{National Institute for Nuclear Physics – INFN, Sezione di Trieste, I-34127, Trieste, Italy}
\email[]{aatrani@gmail.com}


\date{\today}

\begin{abstract}

The disks of active galactic nuclei are a promising source of stellar mass black hole mergers. Mergers that occur close to the supermassive black hole (SMBH) could carry detectable imprints on the gravitational waveform, such as Doppler shifts and strong lensing. Here, we explore an understudied channel for producing such mergers within $\sim 10-40$ gravitational radii of the SMBH. Pairs of stellar mass black holes that migrate inward locked in mean motion resonances are destabilised when general relativistic apsidal precession pushes neighbouring resonances into overlap, and the resonance breaks at a radius that is predicted by a modification of the Chirikov criterion. Repeated close encounters follow resonance breaking, and in most systems the pair eventually merges. Mergers are either direct plunges, or highly eccentric captures in the LIGO band. Precursor GW bursts from close scatters could be detected by next generation detectors such as the Einstein Telescope and DECIGO. For SMBHs of
$\lesssim2\times10^{6}\,M_\odot$, LISA could observe the extreme mass ratio inspiral of the resonant pair before the resonance
breaks, providing an independent probe of this channel.

\end{abstract}



\section{Introduction}

The accretion discs of active-galactic nuclei (AGN) around supermassive black-holes (SMBH) are natural environments for gravitational-wave (GW) mergers with extreme properties, such as highly unequal mass ratios \citep[e.g., GW190814][]{abbott2020gw190814} and hierarchical mergers of massive black holes beyond the upper mass gap \citep[e.g., GW190521 and GW231123][]{abbott2020gw190521,ligo2025gw231123}. A key prediction for these channels is a residual eccentricity of the binary leading to a merger, though detecting this is famously difficult due to strong parameter space degeneracies. However, several GW events have evidence of eccentricity \citep{RomeroShaw2022Eccentric,Gupte2025Eccentric,Planas2025Eccentric}.

Additional `smoking gun' signatures of BBH mergers in AGN would include detecting environmental effects, either from the gaseous disk \citep{zwick2025environmental}, the orbital motion of the binary center of mass around the SMBH \citep{Hendriks2026eccCompanion}, or lensing of the GW signal \citep{Samsing2025LensingAGN,Xu2026AGNlens,Martens2026Stereoscopic}. The latter two effects are potentially detectable even with current ground based detectors \citep{Yang2025LOS,Leong2025lenseConstraints}. However, this requires BBH mergers to occur extremely close to the SMBH, which seems unlikely in the classical picture of migration traps which occur at much greater distances from the SMBH \citep{bellovary2016migration, grishin2024effect, vaccaro2025role} unless there is a fine tuned migration trap near the central SMBH.

In this paper we show that pairs of black holes co-migrating toward the central supermassive black hole in a mean motion resonance (MMR), break out of MMR at a radius of $R\sim 10-40R_g$ depending on the MMR compactness. This leads to repeated Hill sphere encounters between the stellar-mass black holes (sBH) that are tidally mediated by the central SMBH. In this region, GW capture dominates over gas torques. 
We show that this naturally produces either direct plunges, or dynamical captures that retain significant eccentricity that may be detected in LVK searches. We also show that scatters during close encounters of the sBH following resonance breaking produce repeating bursts of gravitational waves, which could potentially be detectable with next generation detectors.

\begin{figure*}
    \centering
    \includegraphics[width=\textwidth]{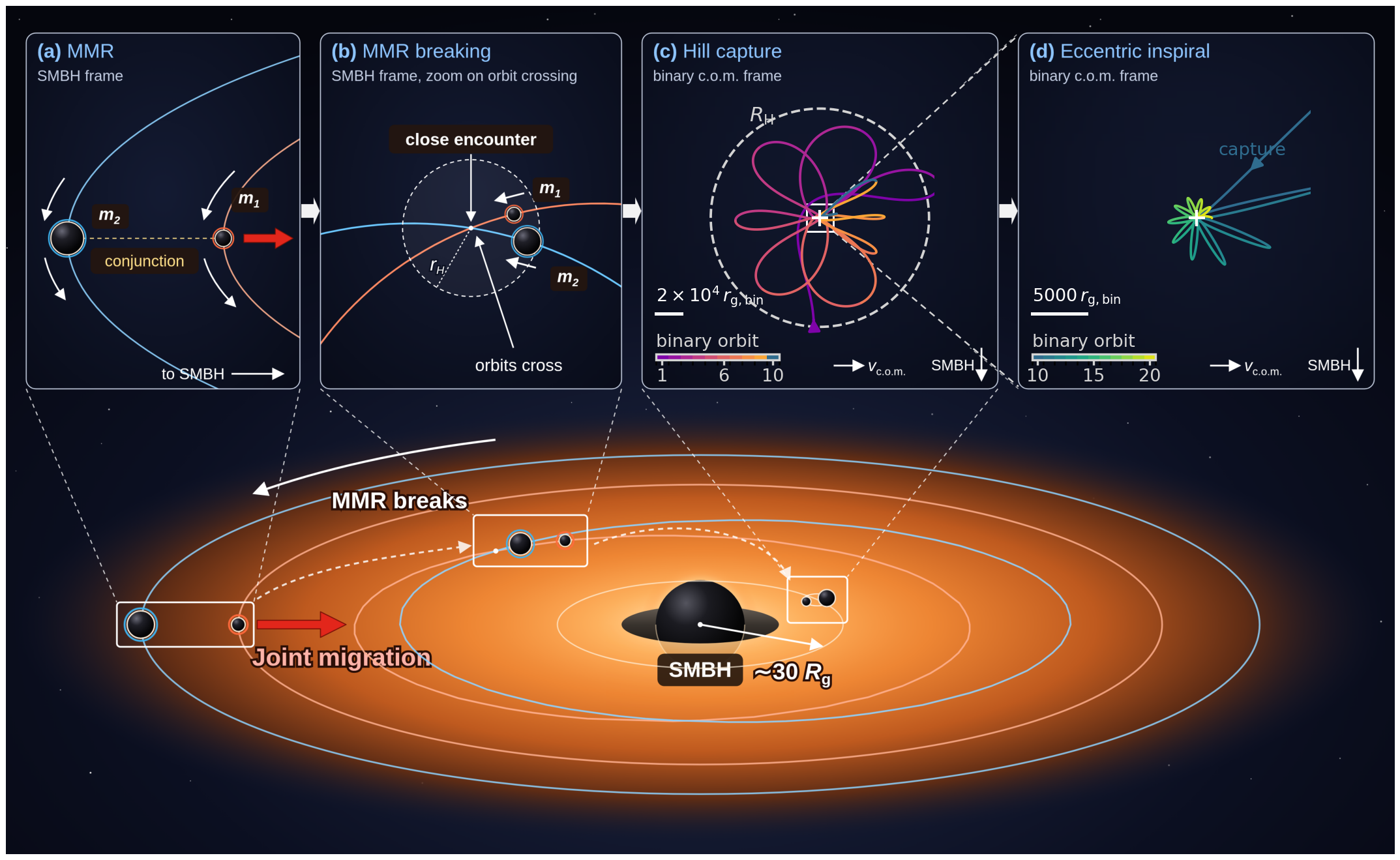}
    \caption{Cartoon illustrating the evolution from MMR formation in the disk to tidal capture and subsequent eccentric inspiral after MMR breaking.
    Panel (c) shows the Hill capture of $m_1$ in the center of mass frame of $m_2$ (orbiting the central SMBH). Panel (d) shows the subsequent eccentric inspiral after a close periapsis $r_p\lesssim r_{p,\rm cap}$, where the evolution is dominated by gravitational wave emission rather than the tidal field of the SMBH.}
    \label{fig:cartoon}
\end{figure*}

The situation we study in this paper is illustrated in Fig. \ref{fig:cartoon}. MMR capture occurs in the outer disk from convergent migration, and the pair co-migrates to the relativistic regime near the SMBH. For systems that remain stable once the migration becomes dominated by gravitational wave evolution (the conditions for which are described in \citealp{moncrieff2026lastingmemrissignaturesmultiple}), we show that the MMR becomes unstable due to mean-motion resonance overlap at a distance $R\sim 10-40R_g$ from the SMBH. 
After MMR breaking, close encounters between the two black holes ensue, with a high probability of eventual gravitational wave capture and inspiral. The large relative velocities in the relativistic regime lead to highly eccentric, or even direct plunge mergers.

In Sec. \ref{sec:MMR_overlap} we review the MMR formation and migration in AGN discs, followed by a derivation of the radius where MMR is broken due to MMR overlap. In Sec. \ref{sec:BBH_cap} we analyze the subsequent Hill captures. In Sec. \ref{sec:GW_obs} we analyze the observability of GW signals, highlighting the rich phenomenology of eccentric captures in DECIGO and LIGO bands. Finally, in Sec. \ref{sec:discussion}, we contrast this channel of sBH mergers with other GW sources and discuss the promise of detecting environmental effects from the central SMBH.

\section{MMR capture, migration, and breaking}\label{sec:MMR_overlap}

As shown in \cite{moncrieff2026lastingmemrissignaturesmultiple}, MMR that forms via convergent migration in the AGN disk can migrate close enough to the central SMBH where migration becomes dominated by GW emission (see also \citealp{yang2019relativistic,peng2024fate,sun2025emriform}). For a pair of sBH of inner and outer masses $m_1$ and $m_2$, respectively, a first-order MMR with index $k$ (i.e. period ratios of $k:k-1$) continue migrating convergently provided:
\begin{equation}\label{eq:k_crit}
    k \gtrsim (1-q^{3/8})^{-1},
\end{equation}
where $q\equiv m_1/m_2<1$. These stable MMR can be detectable by LISA, provided the central SMBH mass $M_{\rm SMBH} \lesssim 2\times10^6M_{\odot}$, for sBH resonant pairs entering the LISA band at distances $R\sim 15R_g$, where  $R_g \equiv GM_{\rm SMBH}/c^2$ is the gravitational radius of the SMBH. Differential apsidal precession leads to the inner eccentricity $e_1\rightarrow0$ and $e_2\approx 0.1$ \citep[see details in][]{moncrieff2026lastingmemrissignaturesmultiple}.

From the condition in Eq. \ref{eq:k_crit} alone, any MMR pair should remain stable in the GW dominated regime, provided $k$ is large enough. However, the value of $k$ is bounded. 
In the low eccentricity limit (applicable for  MMR captures in AGN discs), this limit is given by the Chirikov criterion $k_{\rm ov, N}$ \citep{wisdom1980overlap,deck2013first}:
\begin{equation}\label{eq:k_ov}
    k_{\rm ov, N} = 1+0.51 \left( \frac{m_1+m_2}{M_{\rm SMBH}}   \right)^{-2/7}.
\end{equation}

For $k \gtrsim k_{\rm ov}$, MMRs are unstable and break on short time scales \citep{chirikov1979instability}. Recently, \cite{Gonglewski2026hierarchicalMMR} showed via direct N-body simulations that high $k$ MMRs near the Chirikov limit $k_{\rm ov,N}$ (Eq. \ref{eq:k_ov}) naturally form at migration traps of AGN disks via hierarchical mergers~\citep[see also][]{secunda19,moncrieffmerger2025}. If one of the sBH becomes sufficiently massive to open a gap in the disk \citep{gilbaum2025escape}, the high-$k$ MMRs may migrate towards the central SMBH. It is therefore important to investigate their subsequent evolution.

While an exact $k:k-1$ MMR in the Newtonian regime has a period ratio $P_2/P_1=k/(k-1)$, \cite{moncrieff2026lastingmemrissignaturesmultiple} showed that the MMR coupling forces both $m_1$ and $m_2$ to precess an amount: 
\begin{equation}\label{eq:g_def}
    g \equiv \frac{\Omega_\phi-\Omega_r}{\Omega_{\phi}}=1-\sqrt{1-6\frac{GM_{\rm SMBH}}{R_2c^2}}\approx3\frac{R_g}{R_2},
\end{equation}
where $g$ is the normalized difference between radial ($\Omega_r$) and azimuthal ($\Omega_\phi$) frequencies of a Schwarzschild geodesic  \citep{Cutler1994Schwarzschild} evaluated at the outer bodies position. This shifts the period ratio at exact MMR to:
\begin{equation}
    \frac{P_2}{P_1} = \frac{k - g}{k-1}.
\end{equation}
Neighbouring $k:k-1$ MMRs therefore move closer as $g$ increases closer to the SMBH, leading to overlap of harmonics that are stable in the Newtonian regime.

A simple modification of the Chirikov criterion based on the period ratio shift can accurately account for the instability of MMRs in the relativistic regime: The spacing between neighbouring MMR harmonics is reduced by a factor $1-g$, so a reasonable ansatz for the maximum index MMR a radius $R_2$ from the SMBH would be:
\begin{equation}\label{eq:kov_GR}
    k_{\rm ov,GR}(R_2)= s k_{\rm ov, N}(1-g(R_2)),
\end{equation}
where $k_{\rm ov,N}$ is given by Eq. \ref{eq:k_ov}, and $s\approx 1$ is a parameter to be fitted from simulation. We have written $g$ from Eq. \ref{eq:g_def} explicitly as a function of $R_2$, to emphasise that the MMR overlap threshold decreases as a function of $R_2$.

For a MMR of index $k$ that forms in the Newtonian regime, there is a critical radius $R_{\rm break}$ such that $k_{\rm ov}(R_{\rm break}) \lesssim k$, at which point MMR overlap will drive chaos that breaks the resonance. Defining $w\equiv k/(sk_{\rm ov,N})$ to be the proximity of the MMR to the Newtonian MMR overlap index, we arrive at the MMR break radius:
\begin{equation}\label{eq:modified_chirikov}
    R_{\rm break}= \frac{6R_g}{1-w^2},
\end{equation}

\begin{figure*}
    \centering
    \includegraphics[width=0.95\textwidth]{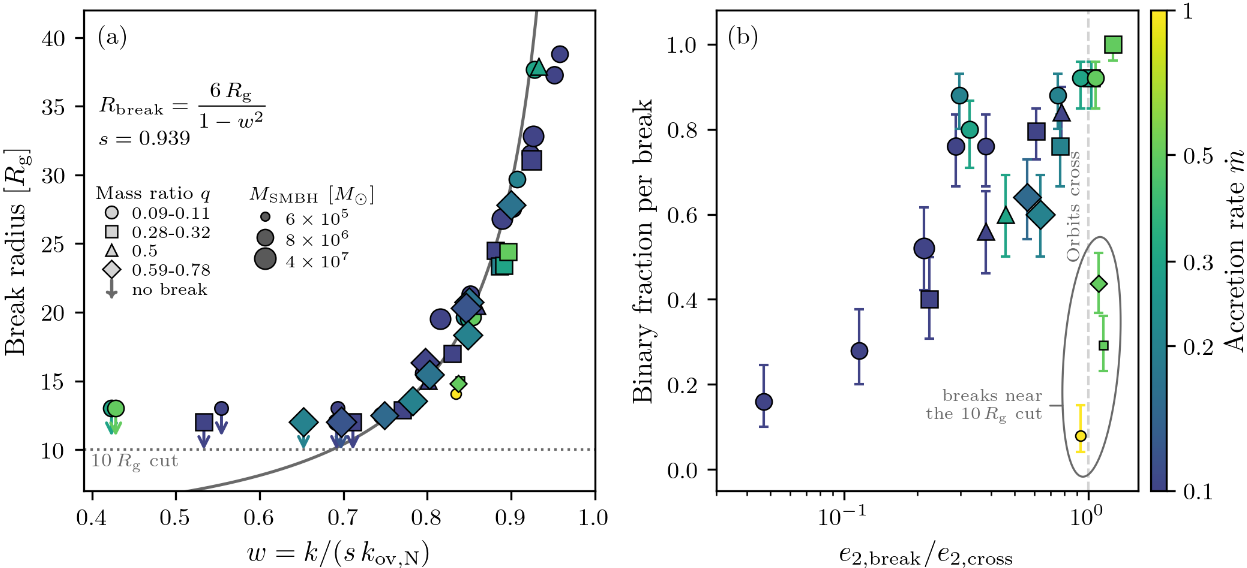}
    \caption{Panel (a): Comparison of modified Chirikov breaking criterion (Eq. \ref{eq:modified_chirikov}, with a fitting factor $s=0.939$) to the average MMR breaking radius of various MMR simulations with various $w$. Panel (b) Binary capture fraction, vs outer body eccentricity $e_2$ - relative to orbit crossing eccentricity $e_{2,\rm cross}=1-\frac{a_1}{a_2}(1+e_1)$ - when the MMR breaks. The binary capture fraction increases to near unity as $e_2 \rightarrow e_{2,\rm cross}$.}
    \label{fig:outcome_data}
\end{figure*}

This simple modified Chirikov criterion gives results consistent with our simulations. In panel (a) of Fig. \ref{fig:outcome_data}, we plot the average MMR breaking radius of various MMR systems of different index $k$, mass ratio $q$, SMBH mass, AGN Eddington accretion rate $\dot m$. We find that the predicted MMR break radius of Eq. \ref{eq:modified_chirikov} is a remarkably accurate predictor of our numerical simulations, with a fitting parameter $s=0.939$ that changes only marginally with all other variables except for $w$. See appendix \ref{sec:appendix_sim_setup} for details of our simulation set-up, and the various parameters of each simulation.

We continue the simulations post-MMR breaking until either one of the sBH $m_1$ or $m_2$ reach a distance $10R_g$ from the SMBH  and forms an extreme-mass-ratio inspiral (EMRI), or the distance between the sBH reaches a distance $10r_{\rm g, bin}$ (BBH merger), where $r_{\rm g, bin} \equiv Gm_{12}/c^2$ is the binary's gravitational radius, and $m_{12}=m_1+m_2$. The  $10r_{\rm g, bin}$ stopping conditions is chosen since the PN approximation becomes invalid past this point, leading to unphysical eccentricity growth \citep[also found in, e.g.,][]{Kocsis2012Levin}.

In panel (b) of Fig. \ref{fig:outcome_data}, we report the fraction of simulations that end in BBH merger, for the same systems. We find that most relativistic MMR breaks lead to a very high fraction of systems ending in a BBH merger ($\gtrsim 80\%$). In particular, the capture probability distribution is strongly correlated with the eccentricity of the outer body $e_2$ at the breaking radius. If $e_2 \gtrsim 0.5 e_{2,\rm cross}$, where $e_{2,\rm cross}=1-a_1/a_2(1+e_1)$ \citep{Hadden2018chaos,tamayo2025unified} is the minimum eccentricity for the orbits of $m_1$ and $m_2$ to cross, MMR breaking tends to be very efficient at producing BBH mergers\footnote{Three exceptions are circled, with the label ``breaks near the $10R_g$ cut'', which have a relatively low capture fraction due to the vicinity of the MMR break to the cutoff radius $10R_{\rm g}$.}.

The impact of GR apsidal precession increases the outer bodies eccentricity in the strong GR regime \citep{moncrieff2026lastingmemrissignaturesmultiple,sun2025emriform}, leading to most MMR breaks having the required eccentricity to efficiently produce BBH mergers. The outcome after MMR breaking with high eccentricity is repeated chaotic exchanges between $m_1$ and $m_2$ (see appendix section \ref{sec:Break_dynamics}, and Fig. \ref{fig:MMR_form_break}), until eventually there is a close enough encounter for GW capture - which generally occurs well after the initial MMR break. Low eccentricity breaks tend to be less efficient due to the additional escape channels that tend to permanently separate the sBH. See appendix section \ref{sec:Break_dynamics} and Fig. \ref{fig:circular_break} for details.

\section{BBH capture}\label{sec:BBH_cap}

\begin{figure*}
    \centering
    \includegraphics[width=\textwidth]{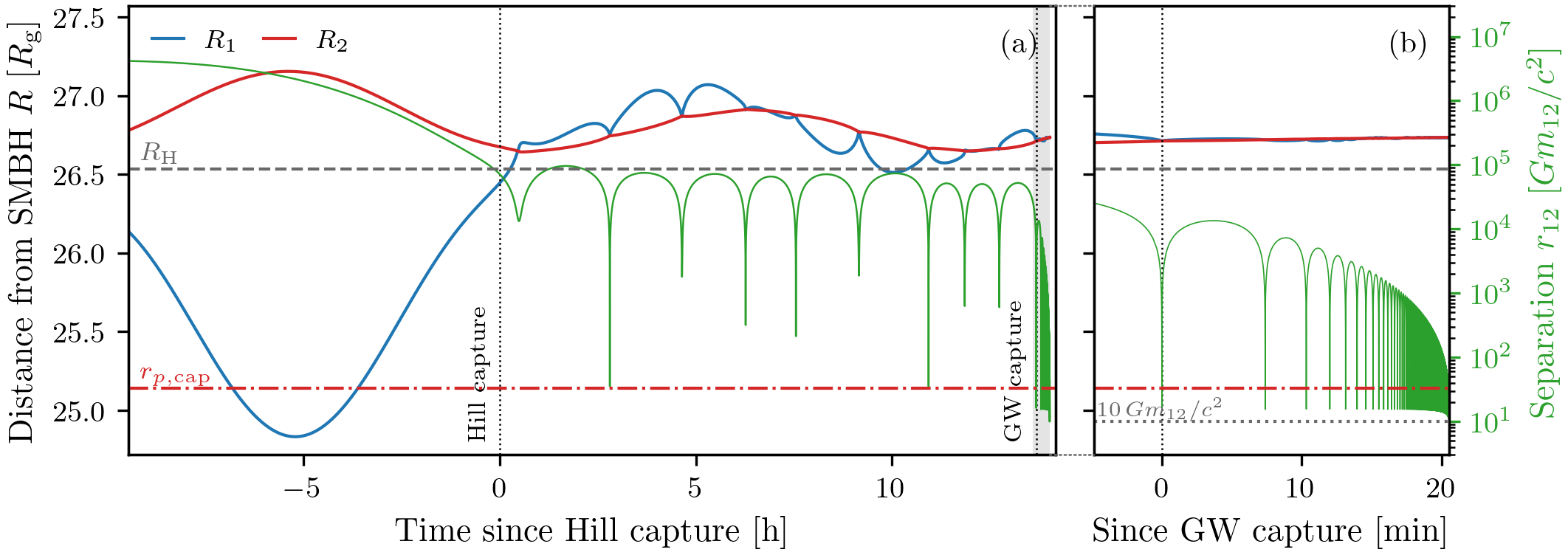}
    \caption{sBH capture following MMR breaking, at a radius $R\approx  26.5R_g$ from the SMBH. Crossing of $m_1$ and $m_2$ orbits leads to a close encounter between $m_1$ and $m_2$, which causes the formation of an unstable sBH binary, where the periapsis passage $r_p \gg r_{p,cap}$ much greater than the capture periapsis, leading to strong orbital perturbations from the SMBH. Around 13 hours after the initial encounter, a close periapsis encounter captures the sBH into a eccentric binary, that inspirals over the next 20 minutes.}
    \label{fig:sBH_orbit_burst}
\end{figure*}

Consider a representative example of relativistic MMR breaking, with $m_1,m_2,M_{\rm SMBH}=2.59M_{\odot},23.2M_{\odot},8\times 10^6 M_{\odot}$ in a MMR of order $k=17$ that breaks at $R_2\approx 29R_g$, and chaotic encounters ensue. Eventually, there is a close encounter that leads to a sBH merger at $R_2\approx 27.5R_g$.  Fig. \ref{fig:sBH_orbit_burst} shows the evolution of the sBH distances $R_1$ and $R_2$ from the SMBH in units of $R_g$, and the relative sBH distance $r_{12}=\left|\bf{r}_1-\bf{r}_2 \right|$ in units of $r_{\rm g, bin}$. The left panel shows the evolution near the close encounter and Hill capture, while the right panel shows the eccentric GW-capture and subsequent decay.

The capture of sBH into a bound binary has been extensively studied in the context of the Hill problem \citep{samsing_nat,Li2022JiaruClose,Boekholt2023Jacobi,tra2024,rom2024AGNgws,Dodici2024Hill}. We find that even if the binary is formally captured, i.e. $E_{\rm bin}<0$ and $r_{12} < R_H$, the vast majority of BBH captures are disrupted by the tidal field of the SMBH. During each apoapsis passage of the binary, the tidal force of the SMBH perturbs the angular momentum of a binary as a random walk. Following \citep{rom2024AGNgws}, we can model this perturbation as a random walk on a characteristic timescale $\tau_{\rm tide}$:
\begin{equation}
    \tau_{\rm tide} \sim \Omega_K^{-1} \frac{r_p}{R_H} \left( \frac{r_a}{R_H} \right)^{-11/2},
\end{equation}
where $\Omega_K=\sqrt{GM_{\rm SMBH}/R^3}$ is the Keplerian angular frequency, $r_a$ is the apoapsis distance, $r_p$ is the periapsis distance, and $R_H=\left( m_{12}/(3M_{\rm SMBH})  \right)^{1/3} R$ is the Hill radius, for $R\equiv(R_1+R_2)/2$.

During each periapsis passage, the sBH experience a nearly parabolic scatter ($e\approx1$), leading to an orbital energy loss \citep{Turner1977}:
\begin{equation}\label{eq:dE_GW}
    \Delta E_{\rm GW}=\frac{85\pi}{12\sqrt{2}}\eta^2  m_{12} c^2 \left(  \frac{r_p}{r_{\rm g, bin}} \right)^{-7/2},
\end{equation}

where $\eta=m_1 m_2/m_{12}^2$ is the symmetric mass ratio.
    
The timescale for GW emission is then $\tau_{\rm GW} \sim (E_{\rm bin}/\Delta E_{\rm GW}) P_{\rm bin}$, where $E_{\rm bin}=Gm_1m_2/r_a$ and $P_{\rm bin}\approx2\pi\sqrt{r_a^3/8Gm_{12}}$. In order for the binary to be stable, the timescale of GW inspiral must be less than the tidal timescale, $\tau_{\rm GW} \lesssim \tau_{\rm tide}$, giving the requirement:
\begin{equation}
    \left(\frac{r_p}{r_{\rm g, bin}}\right)^{5/12}  \frac{r_a}{r_{\rm g,bin}}   \lesssim 1.5 \eta^{1/6} \left( \frac{r_{\rm g,bin}}{R_H} \right)^{-1}.
\end{equation}

\begin{figure}
    \centering
    \includegraphics[width=0.5\textwidth]{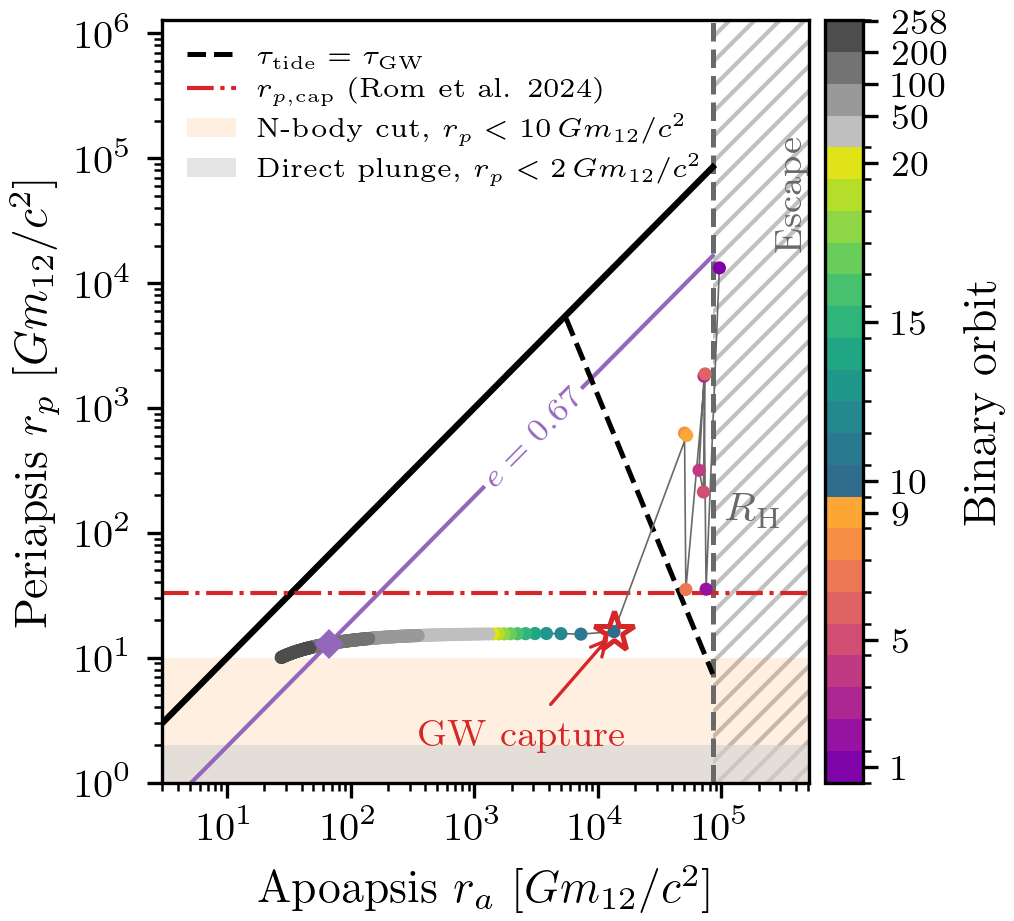}
    \caption{Evolution of periapsis and apoapsis of the formed sBBH after Hill capture. The first 9 orbits after Hill capture are in the $\tau_{\rm GW} > \tau_{\rm tide}$ regime, and there is a random walk in periapsis each orbit, due to the tidal influence of the SMBH. On the tenth orbit, there is a periapsis passage with $r_p <r_{\rm p,cap}$, and a permanently bound binary forms. After this point, the sBBH orbit is decoupled from the tidal field of the SMBH, and the evolution follows an eccentric inspiral. The eccentricity of this system at GW capture is $e\approx 0.998$, and the eccentricity damps to $e=0.67$ when $2f_{\rm orb}=10\rm{Hz}$.}
    \label{fig:peri_apo_evo}
\end{figure}

Fig. \ref{fig:peri_apo_evo}, showing the periapsis and apoapsis distances for the bound sBH at each orbit. In the tidal regime ($\tau_{\rm tide}\lesssim \tau_{\rm GW}$),  there is an initial random walk in $r_p$, with $r_a \sim R_H$ varying by much less. The corresponding orbit in the center of mass frame of the sBH is shown in panel (c) of Fig. \ref{fig:cartoon}.

To escape this tidal regime, the binary needs a single periapsis passage close enough to radiate the excess kinetic energy of the relative motion,
$\Delta E_{\rm GW}(r_p) \gtrsim \frac{1}{2}\mu v_{\rm rel}^2$, where
$\mu = \eta m_{12}$ is the reduced mass, and $v_{\rm rel}$ is the relative velocity between the sBH pair
as they enter the Hill sphere \citep{rom2024AGNgws}. With Eq. (\ref{eq:dE_GW}), this defines the capture
periapsis:
\begin{eqnarray}
    r_{p,\rm cap} &\simeq& \left(\frac{85\pi}{6\sqrt{2}}\,\eta\right)^{2/7}
    \left(\frac{c}{v_{\rm rel}}\right)^{4/7} r_{\rm g,bin} \\
    & \approx & 33r_{\rm g,bin} \left(\frac{\eta}{0.09}\right)^{2/7} \left( \frac{v_{\rm rel}}{1100\rm{km/s}}  \right)^{-4/7} . \nonumber
\end{eqnarray}
This capture periapsis for our fiducial system is shown in Fig. \ref{fig:peri_apo_evo}, where the values $\eta=0.09$ and $v_{\rm rel}=1100\rm{km}/\rm{s}$ from the simulation give $r_{\rm p,cap}\approx 33 r_{\rm g,bin}$. As discussed in more detail in appendix section \ref{sec:cap_regimes}, the very small required capture periapsis is set by the large relative velocities
$v_{\rm rel} \sim e_2 v_K$, where $v_K=R\Omega_K$ is the Keplerian velocity.

If such a periapsis encounter occurs before the tidal torques can unbind the Hill binary, the system becomes permanently gravitationally captured. The subsequent evolution is decoupled from the tidal perturbations, evolving in accordance with gravitational wave emission. This explains the qualitative difference between the chaotic trajectory of the Hill encounter shown in panel (c) of Fig. \ref{fig:cartoon}, and the regular eccentric inspiral shown in panel (d).

Because the chaotic encounters sample the impact parameter $b$ uniformly, and
$r_{\rm p}\propto b^{2}$ for planar encounters, captured periapses
follow $P(<r_{\rm p}) \simeq (r_{\rm p}/r_{\rm p,cap})^{1/2}$ \citep{rom2024AGNgws}. Encounters with
$r_{\rm p}\lesssim8\,r_{\rm g,bin}$ plunge with no inspiral, so a fraction
$\simeq(8\,r_{\rm g,bin}/r_{\rm p,cap})^{1/2}\approx0.5$ of captures are direct
plunges. The plunging fraction rises for faster encounters, see Fig. \ref{fig:cap_cross_section} in appendix section \ref{sec:cap_regimes}.

\begin{figure*}
    \includegraphics[width=\textwidth]{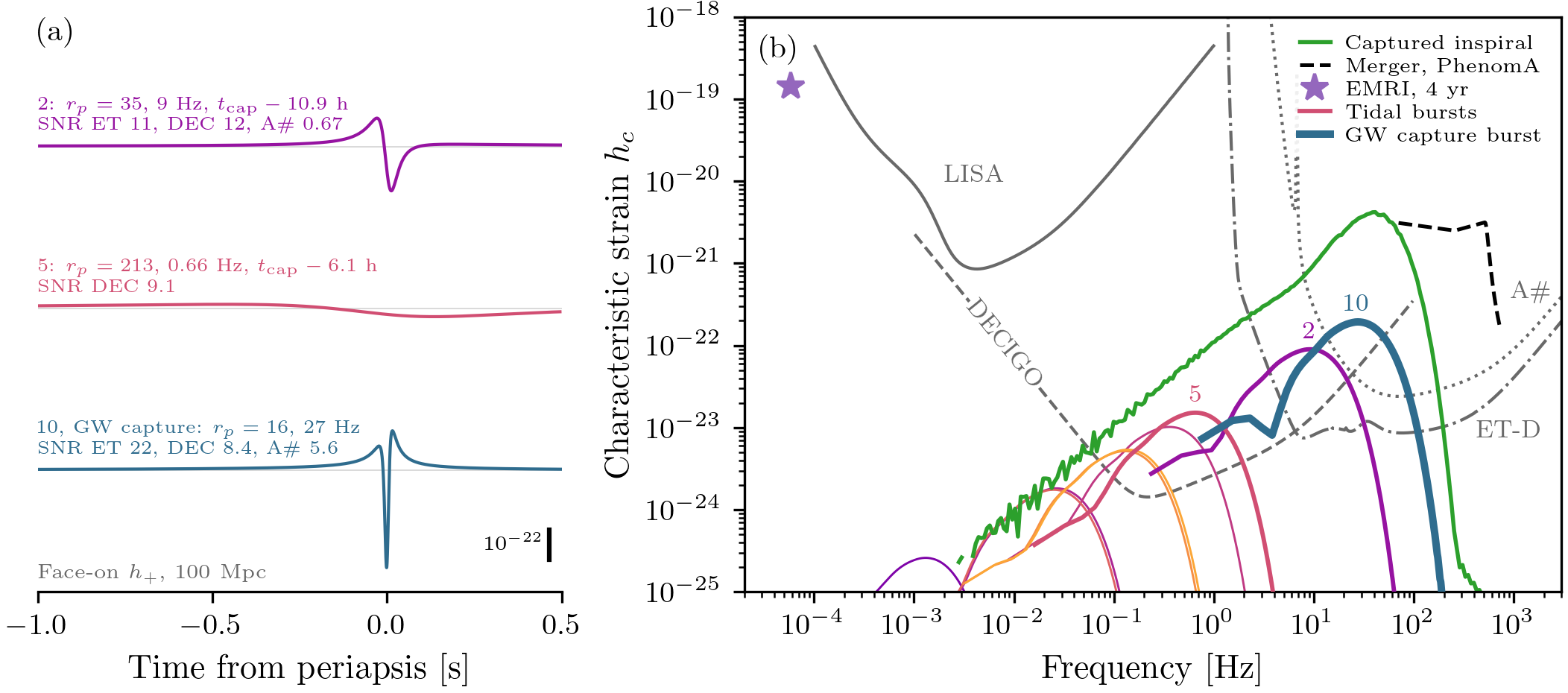}
    \caption{Panel (a): The zoomed in gravitational wave strain near periapsis of various orbits following the Hill capture shown in Fig. \ref{fig:sBH_orbit_burst}. Panel (b): The characteristic gravitational wave strain (from a distance $D=100\rm{Mpc}$) of our fiducial system, compared to the sensitivity curves of various upcoming gravitational wave detectors. Periapsis bursts following Hill capture are coloured to match the binary orbit points showed in Fig. \ref{fig:peri_apo_evo} and panel (a), and the combined strain of the full GW inspiral phase is shown in green.}
    \label{fig:GW_spectra}
\end{figure*}

\section{Gravitational wave signal detectability}\label{sec:GW_obs}

The prospect of detecting high-eccentricity BBH in galactic nuclei has been studied extensively \citep{Kocsis2012Levin,gri18, f19, knee2024, gri25lisa,xuan2026sbhlisa}, generally in the context of eccentricity excited by von-Zeipel-Lidov-Kozai oscillations. The gravitational wave spectrum of our highly eccentric mergers is similar to that from the von-Zeipel-Lidov-Kozai oscillation, with each periapsis passage emitting a burst of broadband GW radiation, peaking at a frequency \citep{wen2003eccentricity}:

\begin{align}\label{eq:f_GW}
    f_{\rm GW} & \simeq  \frac{(1+e)^{-0.3}}{\pi}\sqrt{Gm_{12}/r_p^3}  \\ \nonumber
 & \approx 10\mathrm{Hz} \left( \frac{r_p}{33r_{g,\mathrm{ bin}}}   \right)^{-3/2} \left( \frac{m_{12}}{25.8M_{\odot}} \right)^{-1} \nonumber
\end{align}

We compute the gravitational wave strain ($h_+,h_{\times}$) via the quadrupole formula applied to the center of mass of the $m_1-m_2$ system, as per \cite{gri25lisa}.

The left panel of Fig. \ref{fig:GW_spectra} shows the $h_{+}$ strains for a face on detector at distance $D=100\ \rm{Mpc}$ for several periapsis times.

The signal-to-noise ratio (SNR, $\rho$)  for various detectors, computed as \citep{Robson2019LISA}:
\begin{equation}
    \rho^2=\int \left( \frac{h_c(f)}{\sqrt{f S_n(f)}} \right)^2 d\log f
\end{equation}
where $h_c(f)=2f\tilde{h}(f)$ is the characteristic strain, and $S_n(f)$ is the one-sided noise power spectral density of the detector. We compare the characteristic strain to the sensitivity curves of LISA \citep{Robson2019LISA}, Decigo \citep{Yagi2011Decigo}, Einstein Telescope \citep{Hild2011ET}, and LIGO A\# \citep{lsc2022Asharp}\footnote{For the more conservative A\# baseline estimate of \cite{Sun2026Asharp}, the SNRs decrease by $\approx 20-30\%$.}.

We see in the right hand panel of Fig. \ref{fig:GW_spectra} that all of the tidal bursts lie below the A\# detector sensitivity, while the final GW capture occurs in band, along with the eccentric inspiral and final merger ringdown. A single periapsis burst with $r_p=35 r_{\rm g,bin}$ (shown in purple), occurring $10.9$ hours before the final merger, lies in the ET band. All the tidal bursts, with $r_p > 35 r_g$ occur at too low of a frequency to be detectable by ground based detectors, though many of them could be detected by the proposed DECIGO detectors \citep{Yagi2011Decigo}. 

In general, the SNR of a single GW burst scales as \citep{xuan2026sbhlisa}:
\begin{equation}
    \rho_{\rm burst} \sim h_{\rm burst} / \sqrt{f_{\mathrm{GW}} S_n(f_{\rm GW}}),
\end{equation}
where $h_{\rm burst}\propto m_1m_2/(Dr_p)$. This easily generalises our results to arbitrary systems, provided $r_p\gtrsim r_{\rm p,cap}$ for non-captured bursts.

Because these systems are captured with $e\approx1$ at $r_{\rm p}<r_{\rm p,cap}$, the
capturing passage itself already lies in the ground-based band (Eq. \ref{eq:f_GW}), and the
in-band signal is a train of repeated bursts lasting $\sim20$\,min
(Fig. \ref{fig:peri_apo_evo}) rather than a quasi-circular chirp. Direct plunges instead
produce a single burst followed by the merger and ringdown, which we cannot resolve in
our simulations. Neither signal is well matched by the quasi-circular templates used in
most searches, so such mergers may be missed or mischaracterised \citep[cf.][for
head-on collisions]{Bustillo2021Head}. Nevertheless, these scenarios are a smoking gun of dynamical sBH binary formation, with improved detectability if high eccentricity or dynamical capture waveform templates are used \citep{Gamboa2026EccentricWaveform}. Events such as GW190521 has already been interpreted as such a dynamical capture \citep{Gamba2023GW190521}. Dynamical interactions in gas-poor environments like dense clusters are not expected to exhibit these irregular transient bursts because the dynamical timescales for the scattering process are substantially longer than those that occur in AGN disks. Detecting bursts
from the tidal phase before the final capture, or from earlier strong scatters, would
therefore point to a merger close to an SMBH.

\section{Discussion}\label{sec:discussion}

\subsection{Environmental effects on waveform}

Since we have computed the gravitational wave strain in the center of mass frame of the sBH, the orbital motion about the SMBH is not included in our waveform. The orbital speed, $v_{\rm orb} \approx v_{\rm K}=0.2c \left( R/(25R_g)  \right)^{-1/2}$, about the SMBH leaves several imprints on the waveform.

\textit{Redshift:} Doppler and gravitational redshift for sBH bursts strongly depend on the orientation, modifying the redshift by a factor \citep{Chen1989Doppler}:
\begin{equation}
    1+z \approx \frac{1+\sin{i} \sin{\phi} \sqrt{R_g/R}}{\sqrt{1-3R_g/R}},
\end{equation}
where $i$ is the inclination angle of the AGN disk with respect to the observer, and $\phi$ is the orbital phase. Bursts occurring at opposite sides of the SMBH could therefore bias the masses by up to $\sim 25\%$ \citep{Chen2019redshiftBias}. This will be very noticeable for a tidal burst phase lasting on the order of an orbital period, where $1+z$ will oscillate.

\textit{Lensing: } The cross section for strong lensing of gravitational wave signals can be approximated by the Einstein radius $R_E\approx \sqrt{4R_g R}$, making mergers very close to SMBH an ideal candidate for producing a lensed merger  \citep{grespan2023strong,ubach2025lensing}. The lensing probability for a single burst, marginalised over AGN inclination angles, is approximately \citep{Leong2025lenseConstraints}: 
\begin{equation}
    p(\mathrm{lens}|R) \approx \frac{1}{50} \left( \frac{R}{25R_g}\right)^{-1}.
\end{equation}
If there are repeated bursts, such as through a tidal phase, or many failed scatters, this lensing probability increases \citep{Dorazio2020Lense}. Detecting multiple images of a GW burst from strong lensing in AGN could put strong constraints on the host AGN properties \citep{Samsing2025LensingAGN}.

\textit{Tides:} The eccentric binary is tidally influenced by the SMBH, causing phase shifts in the gravitational wave signal \citep{Samsing2025EccentricPhase,saini2025pericenter}. Burst timing of tidally captured binaries could therefore be used to infer the properties of the SMBH host \citep{Isobel2023inferring}, which would also be useful in host galaxy identification. 

Binary EMRIs are also a promising laboratory for testing general relativity in the strong field regime \cite{wen-biao2019bemrigr}, particularly relativistic effects associated with the SMBH \citep{liu2019binary,Ezquiga2020lensingBeyondGR,cardoso2021tuning,santos2025gravitational,yucheng2025bemriGW,santos2026piano}. However, previous studies generally consider quasi-circular mergers, and performing these tests with the proposed burst like signals likely poses significant data analysis challenges \citep{powell2025burst}.


\subsection{Comparison to other formation scenarios}

\textit{Gas capture:} Outside the region of the AGN disk where gravitational wave emission dominates the BH migration ($R\gtrsim 50R_{\rm g}$), capture of stellar binaries is mediated predominantly by gaseous interactions
\citep[e.g., ][]{tagawa2020formation,li2022hydrodynamical,row23,rowan2024black}. The capture cross section for such captures is $\sim R_H$ \citep{Whitehead24Adiabatic}, much larger than what we find from GW capture. However, in the Sirko Goodman AGN discs we find that the disk is not efficient in capturing BHs at small radii, with gravitational wave emission dominating. The low cross section for GW capture generally requires that there be several close scatters before a final capture occurs. The final capture results in either a direct plunge, or a high eccentricity inspiral. 

\textit{bEMRI formation:} Binary EMRIs have been proposed  either from tidal captures from the nuclear star cluster \citep{xian2018bemri}, at migration traps \citep{peng2021last}, or from MMR breaking of highly unequal mass ratio IMRI-EMRI pairs in AGN disks \citep{peng2023synchronizing,peng2024fate}. The former two channels do not in general produce mergers close to the central SMBH, and therefore are unlikely to produce detectable environmental imprints on the gravitational waveform. The results of MMR breaking discussed in \cite{peng2024fate} are consistent with the chaotic mean-motion resonance overlap mechanism we have explored in this text. We have shown that an intermediate mass black hole is not required, provided the MMR is compact. Such sources of BBH mergers can only occur very close to the central SMBH, where environmental effects are strong. In addition to the unique gravitational wave phenomenology, particularly the high eccentricities, upcoming GW detectors and detection pipelines should be able to confidently identify or rule out such mergers as significant contributors to the observed gravitational wave population.

\subsection{Caveats and future work}


\textit{PN approximation:} The \textit{TSUNAMI} few-body code makes use of a pairwise 3.5PN expansion, which does not account for the cross-terms that couple the potential of stellar mass black hole interaction with the supermassive black hole \citep{will2014incorporating}. Inclusion of such cross-terms could lead to quantitative differences in the binary formation fraction \citep{sharma2026binary}. Any sort of waveform modelling of binary formation would need to go beyond the PN approximation, with the final eccentric inspiral being well approximated by an isolated eccentric inspiral waveforms, with perturbations to the waveform from environmental effects.

These approximations are unlikely to make qualitative differences on the short interaction timescales relevant to the dynamics (though see \cite{Suzuki2020GRstability} for a detailed comparison of Hill stability in GR versus Newtonian dynamics).

\textit{Inclination:} We assumed zero inclination, since gas torques from the disk align the sBH to zero inclination on time-scales much less than the EMRI inspiral time. However, inclinations $\iota \gtrsim r_{\rm p,cap}/R$ could significantly decrease the binary capture probability \citep{rom2024AGNgws}. These small but non-zero inclinations could occur if there is disk warping from the spin of the SMBH \citep{sun2025emriform}, with MMR breaking occurring before both sBH in MMR can re-align with the disk.

\textit{Detection:} In the gravitational wave detectability analysis in section \ref{sec:GW_obs}, we computed the SNR by comparison of gravitational wave characteristic strain with the projected noise power spectral density of upcoming GW detectors. This estimate assumes a complete template bank for the gravitational wave signals, which is challenging to obtain in general for parabolic encounters \citep{henshaw2025hyperbolic} or highly eccentric inspirals \citep{Gamboa2026EccentricWaveform}. Future work should perform more detailed analysis of these signals, including the use of detailed waveform models and the impact of environmental effects. The possibility of detecting these events via several detectors, from ground based to space based, at various frequencies and stages of evolution, could be leveraged to improve signal detectability. Such potential detector synergies should also be explored in future work.

\section{CONCLUSION}

We have shown that compact mean motion resonances break in the relativistic regime of AGN disks, producing a source of eccentric mergers close to the SMBH. Our main findings are:
\begin{enumerate}
    \item Relativistic apsidal precession breaks mean motion resonances at distances $\sim 10-40 R_g$ from the central SMBH. The radius of the $k:k-1$ MMR break is well described by a modified Chirikov criterion, $R_{\rm break} = 6R_g/(1-w^2)$ with $w=k/(sk_{\rm ov,N})$, $s=0.939$, and $k_{\rm ov,N}$ is given in Eq. \ref{eq:k_ov}
    \item When the outer sBH leading up to MMR breaking is moderately eccentric, $\gtrsim 80\%$ of breaks lead to sBH merger, following a chaotic phase of Hill encounters. Lower outer eccentricities are less efficient at producing sBH mergers, usually due to a strong scatter permanently separating the sBH orbits.
    \item The SMBH tide disrupts sBH binary captures with apoapsis $r_a\sim R_H$, so permanent sBH captures require very close periapsis passages $r_p\lesssim r_{\rm p,cap}\approx 10-30r_{\rm g, bin}$. The resulting mergers are either direct plunges or highly eccentric inspirals with $e\gtrsim 0.4$ before the final merger.
    \item Prior to the capture and inspiral phases, GW bursts from close encounters are common (Fig. \ref{fig:GW_spectra}). Detection of these bursts is feasible with upcoming detectors such as ET and DECIGO.
    \item For $M_{\rm SMBH}\lesssim 2 \times 10^6 M_{\odot}$, LISA will be able to detect the orbital motion of the sBH about the SMBH (multiple EMRIs) leading up to MMR breaking, providing another possible probe of this channel.

\end{enumerate}

\begin{acknowledgments}

We thank Nicholas Stone, Mallika Sinha, Alistair McLeod, Megha Sharma, and Alexander Heger for helpful discussions. JWNM, EG and FHP acknowledge support from the OzGrav Research and Innovation Grant. JWNM is supported by funding from the Australian Government Research Training Program. EG acknowledges support from the ARC Discovery Early Career Research Award (DECRA) DE260101802. FHP is supported by a Forrest Research Foundation fellowship. AAT acknowledges support from Fondecyt Iniciacíon grant 11260895. Claude (Anthropic) was used to make the illustrations in Figure \ref{fig:cartoon}, particularly the central cartoon and panels (a) and (b), panels (c) and (d) are outputs of  \texttt{TSUNAMI} simulations.

\end{acknowledgments}

\appendix

\section{Simulation description}\label{sec:appendix_sim_setup}

\begin{figure*}
    \centering
    \includegraphics[width=0.75\textwidth]{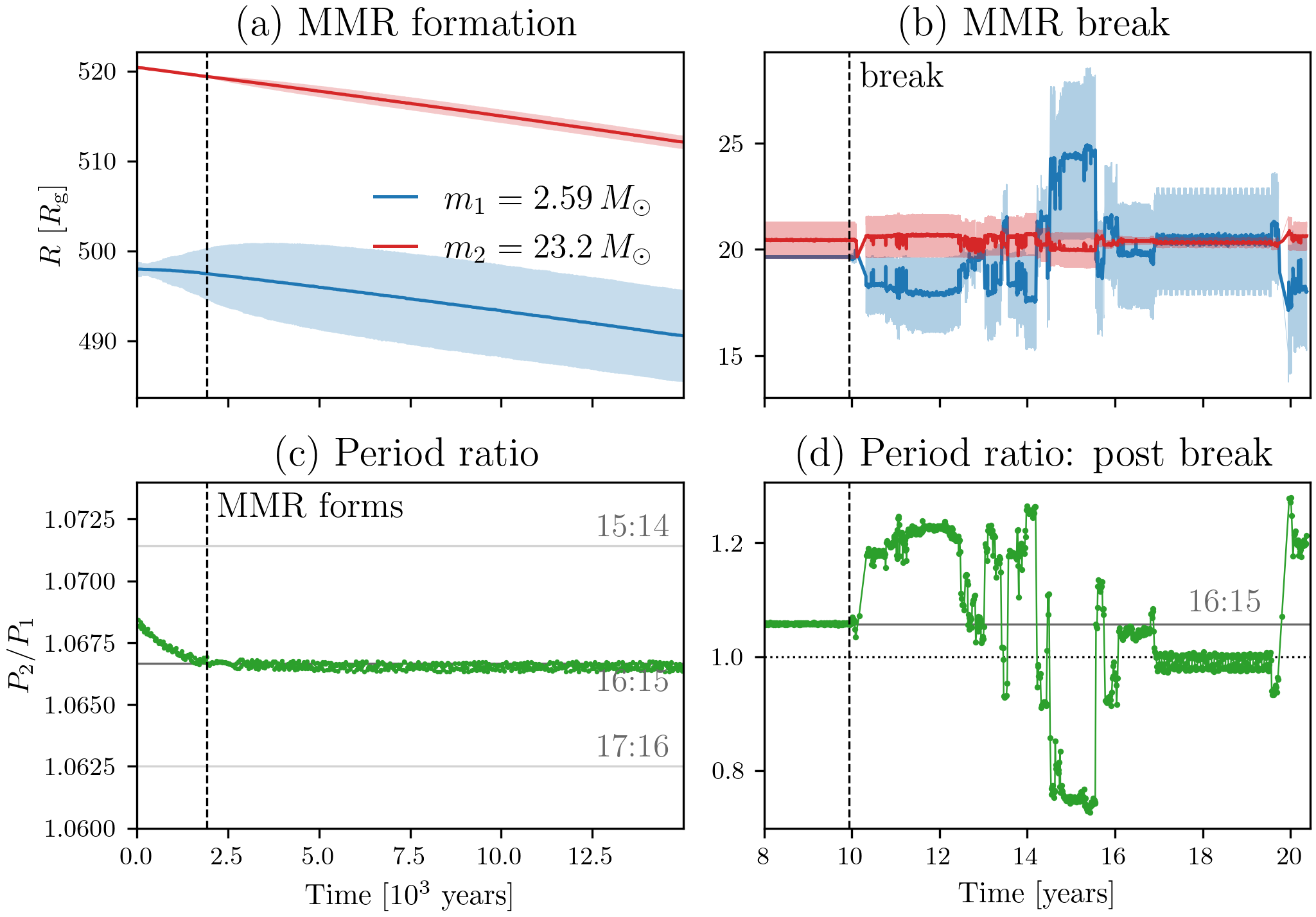}
    \caption{Gas mediated MMR formation at $R_2=508R_g$ locks system into a $k=16$ MMR (see the period ratio in panel (c)). This resonance breaks at a radius $R\approx 20R_g$ due to chaotic overlap. Chaotic evolution follows, with several orbit crossings and eccentricity excitations, though no close encounter can cause a terminal pathway that permanently separates the masses, eventually leading to a merger of $m_1$ and $m_2$.}
    \label{fig:MMR_form_break}
\end{figure*}

\begin{figure*}
    \centering
    \includegraphics[width=0.85\textwidth]{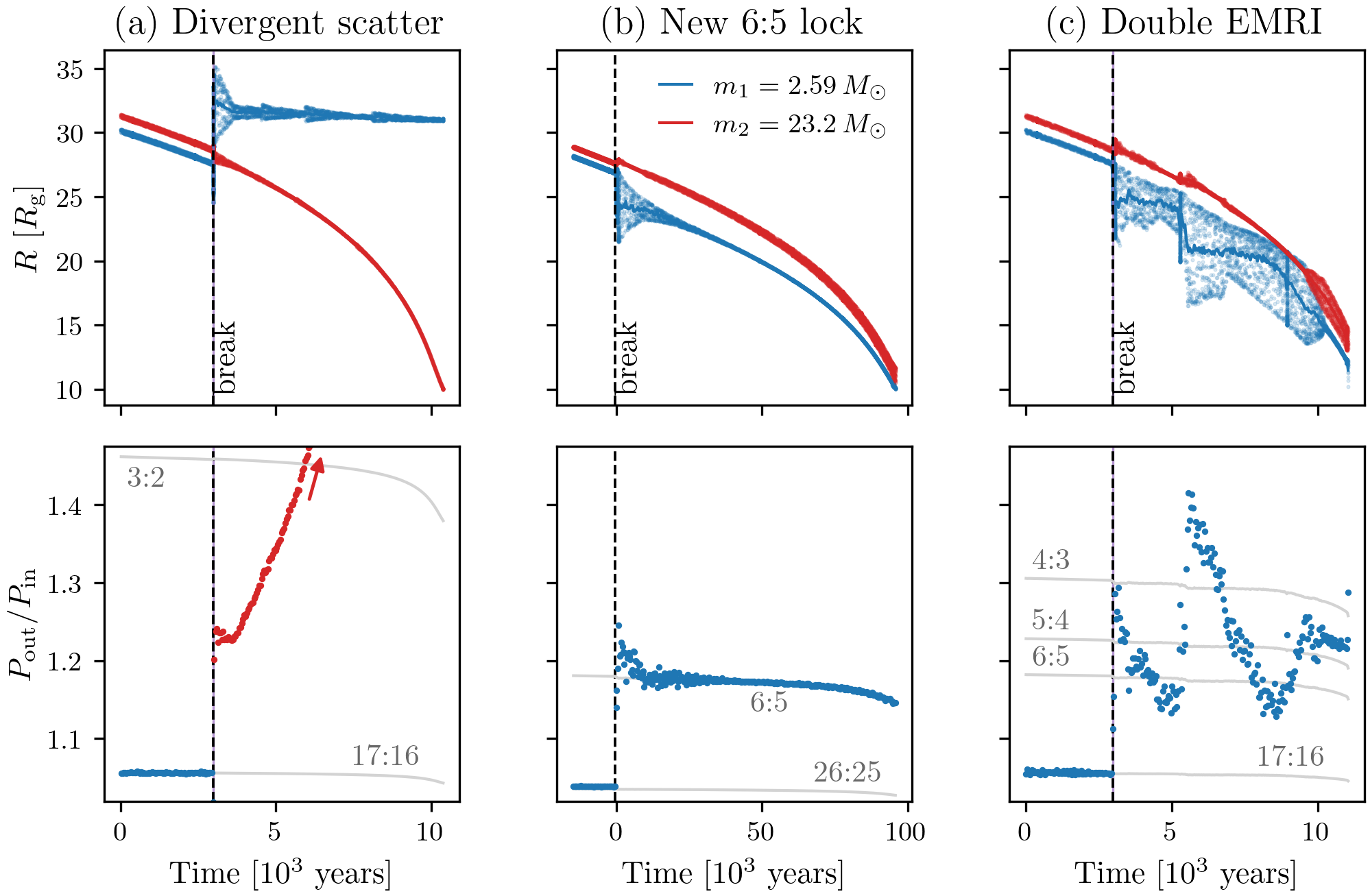}
    \caption{Additional outcome pathways (other than BBH capture) for low eccentricity MMR breaks. A single strong scatter can permanently separate the two objects (a), lead to the formation of a new stable MMR (b), or one object can become an EMRI before there is a chance of BBH formation (c). This leads to a lower BBH merger fraction for systems that break with a low outer eccentricity (relative to the crossing eccentricity, as per panel (b) of Fig. \ref{fig:outcome_data}).}
    \label{fig:circular_break}
\end{figure*}

We use the few-body code \texttt{TSUNAMI} \citep{tsunami-code,tra2024} coupled to Sirko-Goodman AGN discs models \citep{SirkoGoodman2003} as implemented in \texttt{pAGN} \cite{pAGN-code} with semi-analytic prescriptions for migration torques \citep[identical setup to the recent papers][]{moncrieffmerger2025,moncrieff2026lastingmemrissignaturesmultiple}. For this study, the relevant dynamics is purely gravitational, as implemented by the post-Newtonian terms, both conservative and dissipative, up to 3.5PN order. All dynamics considered in these simulations occurs in the regime where the migration torques from GW emission are significantly greater than any migration torques from the disc. We find that repeating encounters with disk migration torques removed does not lead to significant changes in the statistical outcomes studied. However, the disk interactions are crucial in determining the initial MMR capture, and the eccentricity at the breaking radius, and therefore the outcome statistics after MMR breaking.

We determine the MMR breaking location by tracking the MMR resonance angles $\theta_{1,2} =k\lambda_2-(k-1)\lambda_1-\varpi_{1,2}$ (see \cite{moncrieff2026lastingmemrissignaturesmultiple} for details), where $\lambda_i$ and $\varpi_i$ are the mean longitude and longitude of pericenter of body $i$. In resonance, each of these angles will be bounded below some amplitude. After MMR breaking, the angles start circulating.

\begin{figure}
    \centering
    \includegraphics[width=0.5\textwidth]{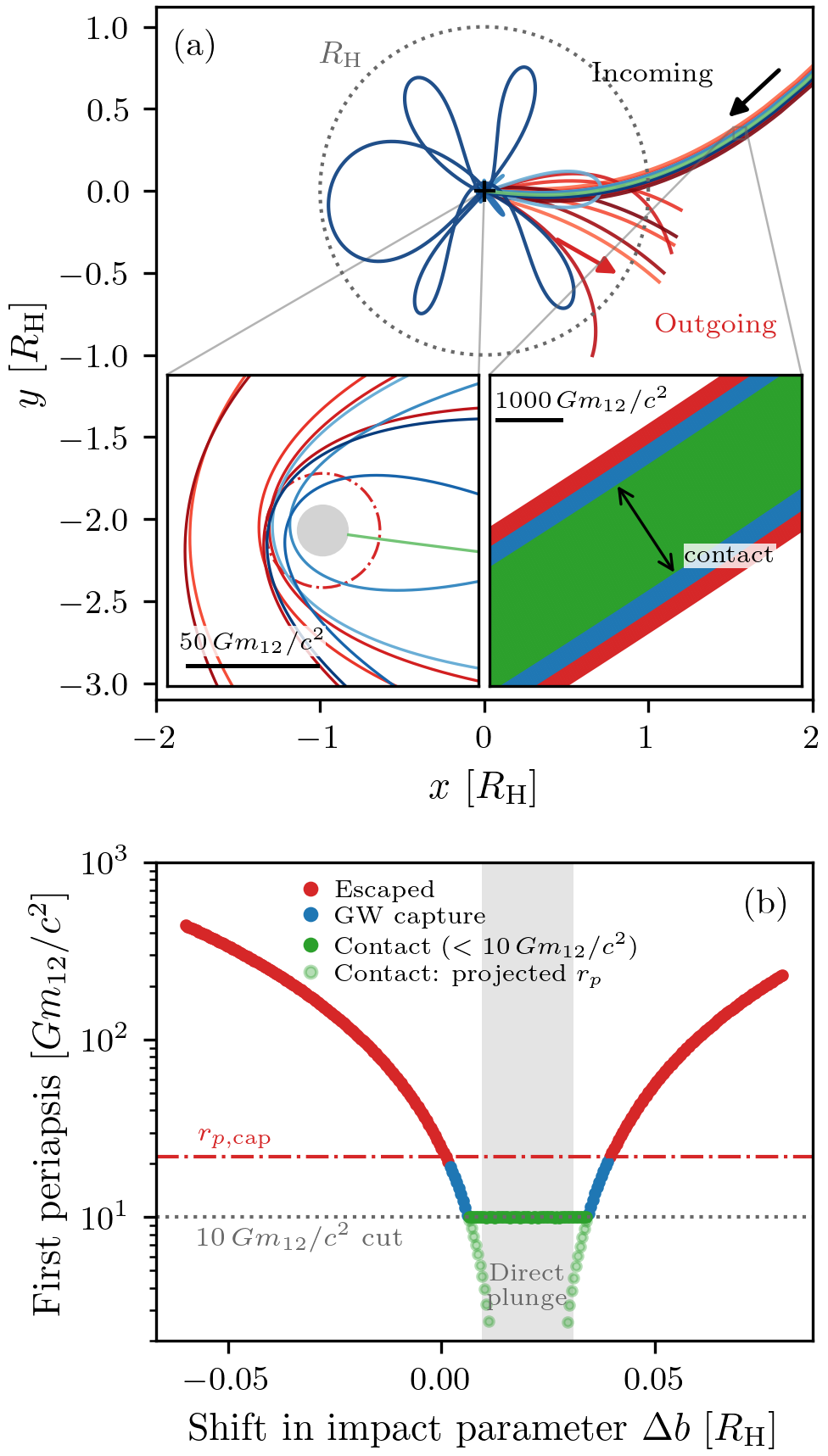}
    \caption{BBH capture cross section for crossing orbits near the SMBH. Orbits shown in red escape after a first periapsis passage, blue are captured with $r_p>10r_{\rm g, bin}$ and then undergo an eccentric inspiral, while the green points have a periapsis $r_p<10r_{\rm g,bin}$ which is not resolved by our simulations. Observe that most bound encounters have impact parameters below what is resolvable by our code, and likely will result in direct plunges.}
    \label{fig:cap_cross_section}
\end{figure}

\begin{figure*}
    \centering
    \includegraphics[width=0.9\textwidth]{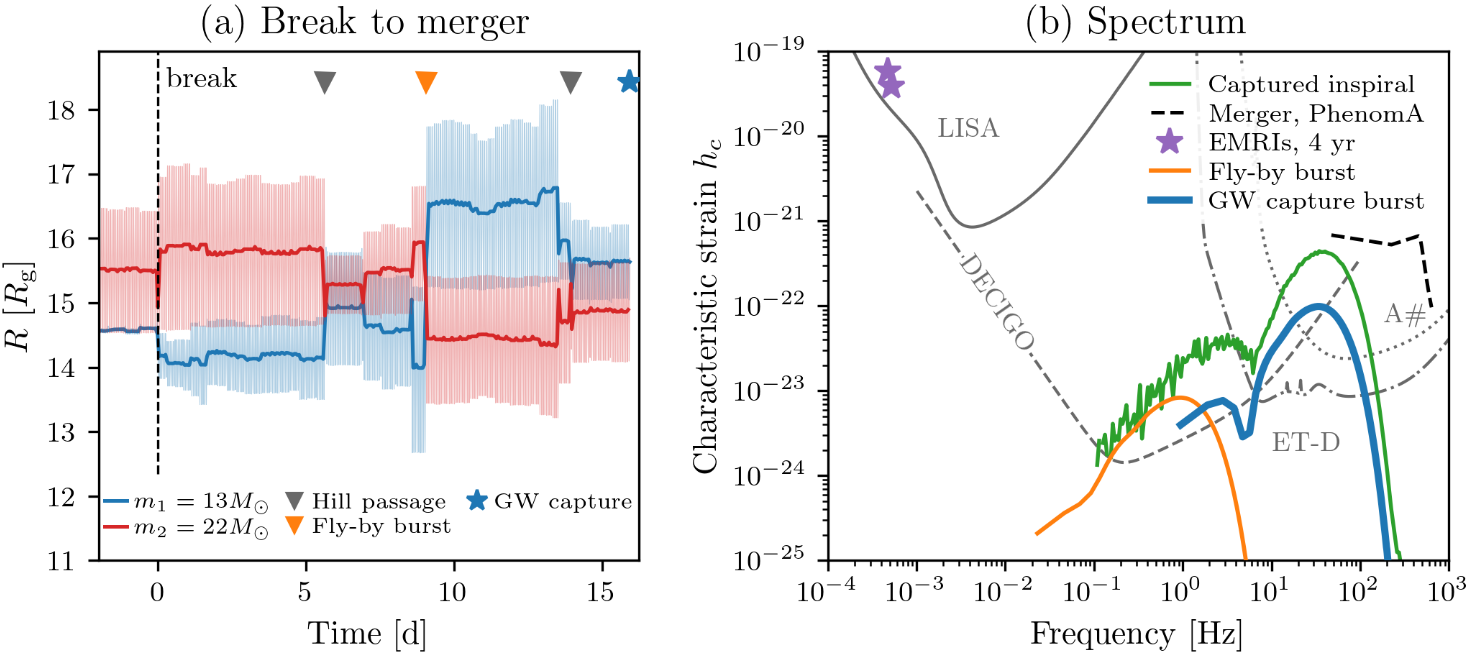}
    \caption{An example of a system whose orbital motion about the SMBH is detectable by LISA, and the sBH inspiral and GW capture is detectable with A\#. A $k=10$ MMR with masses $m_1,m_2=13M_{\odot},22M_{\odot}$ orbiting an SMBH of mass $M_{\rm SMBH}=2\times 10^6 M_{\odot}$ breaking at a radius $\approx 15R_{\rm g}$ from the central SMBH. One flyby burst (shown in orange) 10 days after MMR break peaks in the DECIGO band, and the GW capture (shown in blue) 5 days later peaks in the LIGO band. All strains are computed from a distance $D=1\rm{Gpc}$, with the larger sBH masses and closer distance from the SMBH increasing the detector horizon significantly compared to the fiducial system studied in the main text.}
    \label{fig:LISA_break}
\end{figure*}

We primarily discussed one representative example of MMR breaking and BBH formation for illustrative purposes, but to obtain statistics we ran many suites of simulations with various AGN disk parameters (varying $M_{\rm SMBH}, \dot{m}$, but keeping $\alpha=0.01$ fixed), sBH masses, and MMR indices $k$ to obtain statistics on the outcome fractions. The mean breaking radius as a function of $w$ is shown in panel (a) of Fig. \ref{fig:outcome_data}. We did not find a significant correlation between the breaking radius and any of the other parameters we varied. Changing the location where the MMR forms in the disk does not seem to appreciably change the breaking radius, or the outcome statistics. 

To obtain the binary formation fraction for each simulation (panel (b) of Fig. \ref{fig:outcome_data}), we perturb the position by a factor $\mathbf{r}\rightarrow(1+\delta)\mathbf{r}$ where $\delta$ is drawn from a standard normal distribution and multiplied by $10^{-10}$\footnote{We checked that changing the multiplication factor from $10^{-12}$ to $10^{-4}$ does not lead to a noticeable statistical difference in the results. However, choosing a factor $\lesssim 10^{-14}$ can lead to floating point errors, and factors $\gtrsim 10^{-4}$ can lead to unphysical perturbations to the MMR libration.}. We perturb the orbit 200 orbital periods prior to the MMR break in the original simulation, and report the fraction of simulations that end in the merger of $m_1-m_2$. We find that because the dynamics post MMR breaking is chaotic, this small perturbation gives equivalent statistical results to rerunning the whole EMRI inspiral from capture. Each simulation is restarted 25 times, and the $68\%$ Wilson interval error bars are reported.

\section{Post MMR dynamics}\label{sec:Break_dynamics}

The dynamics of the sBH after MMR breaking depend strongly on the parameters of the MMR at the breaking location. Consider an AGN disk with $(M_{\rm SMBH},\dot m, \alpha)=(8\times 10^6M_{\odot}, 0.5, 0.01)$, with embedded sBH of masses $(m_1,m_2)=(2.59M_{\odot},23.2M_{\odot})$. We initialise $m_1$ at a semi-major axis $a_1=496R_g$, and $m_2$ just outside the $16:15$ MMR commensurability at $a_2\approx 520R_g$. The orbits convergently migrate, and are captured into a $k=16$ MMR, as shown in the top panels of Fig. \ref{fig:MMR_form_break} (see \citep{moncrieff2026lastingmemrissignaturesmultiple,moncrieffmerger2025} for details on the numerical setup). In the Newtonian regime, $k_{\rm ov,N}\approx19.9$, so $w=0.856$, hence the MMR is expected to break at a radius $R\sim 22.5R_g$. The MMR ends up breaking at $R\approx 20R_g$, as shown in the bottom panels of Fig. \ref{fig:MMR_form_break}.

Notice that that orbits of $m_1$ and $m_2$ in panel (c) are crossing leading up to break, with the apoapsis distance of body 1 $r_{a,1}=a_1(1+e_1) \gtrsim r_{p,2}=a_2(1-e_2)$ being greater than the periapsis distance of body 2. However, when in MMR, phase protection prevents close encounters (similar to the Pluto Neptune resonance in our solar system,  \citealp{malhotra95}). After MMR breaking, the removed phase protection quickly leads to close encounters between $m_1$ and $m_2$, leading to various orbit crossings ($P_2/P_1-1$ changes sign) and eccentricity excitation. This leads to many Hill encounters between the sBH over several years.

What distinguishes this source of sBH mergers from chaotic encounters at a migration trap \citep[e.g.,][]{Li2022JiaruClose}, are the various ``escape channels'' that can permanently separate the sBH, preventing sBH merger. This makes circular breaks, where $e_2 \lesssim 0.25 e_{2,\rm cross}$ at breaking, less efficient at sBH capture. Examples of these can be seen in Fig. \ref{fig:circular_break}. Panel (a) shows a strong scattering that ejects the lighter $m_1$ to a radius where divergent gravitational wave migration separates the bodies. Panel (b) shows a scatter of $m_1$ far enough inward that subsequent GW migration forms a more stable lower $k$ MMR \citep{raymond2008MMRscatter} - though this MMR would eventually break again once the system gets close enough to the SMBH. Finally, (c) shows an unstable situation where several scatters occur over a long timescale, until eventually $m_1$ reaches the $10R_g$ cut-off of our simulation.

The prospect of detecting a stable multiple EMRI system that breaks out of MMR and forms a detectable sBH merger would be a remarkable opportunity to confirm this formation channel, though this would likely require an EMRI breaking $\lesssim 10R_{\rm g}$ from the SMBH in order for the dynamical timescale to be within the LISA observation window.

\subsection{Capture regimes}\label{sec:cap_regimes}

The capture outcome probabilities depends on which regime occurs. Circular breaking leads to an ergodic filling of the phase space of overlapping MMR modes, with low angular momentum low eccentricity encounters. These match the ``shear dominated'' encounters (e.g., \citealp{goldreich2002, goldreich2004coagulation, rom2024AGNgws}). Meanwhile, eccentric breaking leads to higher angular momentum, dispersion dominated encounters, with relative velocities $\sim e v_{\rm K}$.

This mechanism for such a low GW capture probability per encounter can be seen in Fig. \ref{fig:cap_cross_section}, where we show a series of encounters in the relative center of mass frame of $(m_1,m_2)=(2.59M_{\odot},23.2M_{\odot})$ masses orbiting a $M_{\rm SMBH}=8\times 10^6 M_{\odot}$ SMBH (as in the fiducial case studied in the main text), but at a distance $R=21R_g$ and higher relative velocity $v_{\rm rel}=2260 \rm{km}/\rm{s}$. We reload the simulation many times at slightly different impact parameters to show the capture cross section.

Most impact parameters below the $r_{\rm p, cap}$ threshold lie below the $10r_{\rm g, bin}$ cutoff of our PN approximation. This simulation was found by resolving the close encounters of our fiducial simulation, and reloading the simulation with the smallest $r_p$ which did not result in a bound binary. We then reload the simulation when the center of mass distance between $m_1$ and $m_2$ is $3R_H$, and rescale the $m_1$ position $\mathbf{r}\rightarrow\mathbf{r}(1+\epsilon)$, and the velocities $\mathbf{v}\rightarrow\mathbf{v}/\sqrt{(1+\epsilon)}$, where $\epsilon=\Delta b R_H/|\mathbf r|$. This scaling is chosen to keep the eccentricity $e_i$ fixed, but moving the guiding centre, emulating randomised encounters between differentially precessing orbits with eccentricities set by the post MMR breaking interaction.

Projecting the impact parameters past the cutoff of $10r_{\rm g, bin}$ shows that a large fraction of such BBH mergers are going to be direct plunges, or possibly zoom-whirl ~\citep{Sperhake2009zoomwhirl}.

\section{LISA coincident detection}\label{sec:LISA_coincident}

\subsection{LISA detectability}

We can estimate the detectability of a EMRI on a quasi-circular inspiral as \cite{xuan2026sbhlisa}:
\begin{equation}
    h_{c, \rm LISA}(f) \simeq \sqrt{\frac{4}{5}}h_{0,i}(f) \sqrt{f T_{\rm obs}},
\end{equation}
where $h_{0,i}(f)$ is the strain amplitude:
\begin{eqnarray}
    h_{0,i} =\frac{4G^2 M_{\rm SMBH} m_i}{c^4 D R_i},
\end{eqnarray}
where $f=\Omega_K/\pi$ is twice the orbital frequency of the EMRI, and $D$ is the distance to the source. Comparing $h_{c,\rm LISA}(f_{\rm break})$ to the LISA sensitivity curve $\sqrt{f_{\rm break} S_n(f_{\rm break}})$ for an observation time $T_{\rm obs}=4$ years gives an estimate for the detectability of the EMRI signals. 

For the fiducial system considered in Fig. \ref{fig:GW_spectra}, the GW frequency of the EMRIs $f_{\rm GW} \approx 0.1 \rm{mHz}$ is too low a frequency to be detectable by LISA. 

Consider instead an AGN disk with parameters $(M_{\rm SMBH}, \dot m, \alpha)=(2\times 10^6 M_{\odot}, 0.5, 0.01)$, and a pair of sBH of masses $(m_1,m_2)=(13M_{\odot},22M_{\odot})$ that are captured into a $k=10$ MMR. Using Eq. \ref{eq:modified_chirikov}, we have $w=0.84$, and therefore an expected break radius $R_{\rm break}=20.4R_g$. In our simulation, we find that setting up this MMR at a radius of $150R_g$ in this disk leads to MMR breaking at a radius $R_2=15.6R_g$, as shown in panel (a) of Fig. \ref{fig:LISA_break}. Out of 48 simulations run, 21 end with sBH merger, which is a relatively small fraction given $e_{2,\rm break}/e_{2\,\rm cross}\approx 1$. This is likely an artefact of the MMR breaking so close to the cutoff $10R_g$. Many simulations are ``cutoff'' by an eccentric passage within $10R_g$ of the SMBH, ending the simulation, even if a later encounter may result in sBH merger.

The relatively small $M_{\rm SMBH}$ mass and radius $R_2$ mean the orbital motion of the sBH about the SMBH is ideally placed to be detectable by LISA. Future work considering strong field effects on EMRIs locked in mean motion resonances, and the dynamics after breaking, are a promising avenue of future research.

\bibliography{main_sample701}
\bibliographystyle{aasjournalv7}

\end{document}